\documentclass[11pt]{article}

\usepackage{iftex}
\ifXeTeX
  \usepackage{fontspec}
\else
  \usepackage[T1]{fontenc}
  \usepackage{lmodern}
\fi
\usepackage[letterpaper,margin=1in]{geometry}
\usepackage{amsmath,amssymb}
\usepackage{booktabs,array}
\usepackage{graphicx}
\usepackage[hidelinks]{hyperref}

\graphicspath{{figures/}}
\newcolumntype{P}[1]{p{#1}}

\title{When Does a Filtered Finding Count as a Miss?\\
A Case Study of AI-Assisted Smart Contract Auditing}
  \author{MINGRUI LI\\[2pt]
    \normalsize Northwestern University\\
    \normalsize\texttt{mingruili2027@u.northwestern.edu}}
  \date{December 2026}

\begin{document}
\maketitle

\begin{abstract}
An issue can be absent from a final audit queue because the system never described its
mechanism or because review failed to retain a matching observation. We trace four historical
reference issues through 236 observations and 17 final candidates in one smart contract audit.
Three model reviewers credited the same two observations as complete matches to one issue at
discovery and found none in the final queue. The third reviewer reported prior exposure to an
aggregate score.
A human reader who could not see the model labels answered by hand on a shuffled, renumbered
sample of 24 observations, judging the first of the two a complete match and the second a
partial match; a second sheet, whose labels all matched an AI trial answer, judged both complete. The same reader judged
two further observations complete matches to another issue, which no model had judged complete;
both had been excluded at initial review.
One matching observation received a scope exclusion that assumed control of a price provider,
although the contest report allowed valid updates from that provider; without seeing any model's
assessment, the reader also judged that premise to conflict with the report.
The other was the tenth item in a batch whose response judged only the first nine.
An earlier positive control on the same
contest showed a related pattern inside single model calls: a reference mechanism described in
the model's reasoning and then dismissed. Prior disclosure independently supports excluding a
later resubmission of the issue. For each reference issue, we propose recording whether the tool
recognized it, whether its recorded action label matched the independently assigned reference
action regardless of the ground it cited, and whether the reason it gave at the time justified that
action. The last judgment checks both the evidence for the premises and the inference drawn
from them.
\end{abstract}

\section{Introduction}
In a retrospective audit of Metric smart contracts, two model-generated observations described an
issue that a public contest had rated Medium. A reader inspecting all 17 final candidates would see
neither observation. The initial classifier had assigned a scope exclusion to one and no judgment to
the other. Even an evaluator who correctly scores the final list can therefore misidentify the stage
responsible for a miss.

The same public contest report plays two roles. It supplies a reference against which to score
detection, and its publication establishes prior disclosure under the project's subsequent bounty
rules. A later resubmission can be ineligible even when the reason given by the audit system
conflicts with the historical evidence. Assessing that reason requires the original decision text.

We ask two questions. \emph{RQ1:} At which review stage did each credited observation cease to be
visible, and how sensitive is that result to partial credit and reading depth? \emph{RQ2:} For the recorded
scope exclusion, do the written rules support excluding a resubmission, and does the historical
record support the premise the model actually cited? We answer the first by joining archived
records by identifier and the second by comparing the judgment with the contest report and dated
policy evidence.

\subsection{What a final miss can identify}
Fix one reference issue $r$, one reviewer, and one matching criterion. Let $M_r$ contain the identifiers
of all initial observations the reviewer credits to $r$, and let $Q$ contain the identifiers in the final
queue. The queue score for $r$ is zero precisely when $M_r \cap Q = \emptyset$. Two histories meet this condition.
In one, $M_r$ is empty. In the other, it contains a matching observation and every such observation
is outside $Q$. A reader given only the final queue observes the same absence in both histories.
This argument assumes that later stages select from the original observations and preserve their
identifiers, which we check in the Metric archive.

This distinction gives concrete tests for competing explanations. Finding even one complete
match in the original text rules out discovery-stage absence for that reference under the stated
criterion. A stored exclusion calls for an examination of the factual premise given for it. An empty
judgment calls for a check of whether the observation reached the classifier and appeared in its
response. If all that can be established is $M_r = \emptyset$, the reason the model failed to express the
mechanism remains open. Matching is a judgment about text and can itself vary across reviewers,
as the partial matches below illustrate.

\section{Related work}
\paragraph{What counts as detection?} Bonomi et al.\ evaluate analysis tools against findings accepted in
historical contests~\cite{bonomi2024}. In the Detect task of EVMbench, a judge compares the agent's submitted
report with each reference vulnerability~\cite{wang2026evmbench}. This measures what the submitted report communicates.
Peng et al.\ also show that detection results vary across model configurations and datasets
and raise the possibility of prior exposure to public contest data~\cite{peng2026}. Our historical report was
public before the archived run. The resulting counts characterize the trajectory of this run and
provide limited evidence about performance on unseen contracts.

\paragraph{Where did a reference match disappear?}
Khalid et al.\ report top-$K$ detection on two smart contract benchmarks after normalizing outputs
from seven tools~\cite{khalid2026}, so rank has precedent as an evaluation choice. Here,
 linking each credited observation to its recorded disposition reveals which
of two observations received an exclusion, which never received a judgment, and which historical
issue each reviewer recognized at a given reading depth.

\paragraph{Why was a report excluded?} Shafigh et al.\ study why bounty programs reject reports~\cite{shafigh2021}.
Zheng et al.\ analyze 9,942 disclosed bounty reports, including 1,400 labeled invalid, and develop
a taxonomy of rejection reasons for information disclosure reports~\cite{zheng2025}. In the Metric case we
ask two questions about a particular exclusion. Would the published rules support excluding a
resubmission? Does the historical evidence support the factual premise the model actually cited?
Keeping both answers preserves a distinction that a single agreement score would erase.

\section{Study setting and case selection}
The archive arose from a practitioner's effort to decide which AI-generated observations warranted
human review. Among 53 Metric run directories with manifests, 24 contain a top-level report. The
directories include interrupted attempts, controls, and repeated reviews of the same input. We
selected the Periphery run because its grading plan names the reference issues, its code version is
identifiable, and its initial observations can be joined to both rounds of classification. A later review
of the same input permits a comparison of reading depth. The selection also has a dated design
history. Earlier the same day, the pipeline's predecessor failed a positive control on the Oracle and
Pool contracts of the same contest (Appendix~\ref{app:controls}). The answer key, whose file was last modified
before the Periphery run began, already listed Periphery as a reserve control. File timestamps are
internal records, not independent attestations. Appendix~\ref{app:archive} describes the wider archive.

The Metric contest report of 15 September 2026 lists nine medium-severity issues~\cite{metricreport}. We use
the four Periphery issues selected in the original grading plan. The archived November run used
a contract source tree matching the project's published contest-version identifier~\cite{metriccode}. The unit of
analysis is a reference issue. Two observations matching one issue count once.

\paragraph{Chronology and access to reference answers.} The September report supplied the four reference
issues. The 27 November internal grading plan specifies the version, issue set, and original
scoring rule, and directs that the answer materials be kept out of the audit prompts. This is
an internal dated record. The public report already existed, so its separation from the prompts
leaves prior model exposure unknown. The audit ran on 27--28 November. The next review, on
28 November, reused the same discovery file after the answers were known. The two subsequent
model assessments of the original observations and the policy assessment were collected for this
retrospective analysis. Only the first audit supplies the primary trajectory.

\section{Methods}
\subsection{How the audit produced its review queue}
The November run manifest lists 30 target files at commit \texttt{a1d3480} and identifies \texttt{deepseek-flash}
for code mapping, observation generation, initial classification, and second-pass review. The model's
initial observations described a proposed mechanism, triggering condition, and consequence, with
references to the code. At this stage each observation was a claim to be assessed. The run assigned
each observation an identifier that persisted through both review stages. We used these identifiers
to reconstruct the transitions in Table~\ref{tab:stages}.

\begin{table}[htbp]
\caption{What the original audit recorded before retrospective grading. Counts refer to observation identifiers.}
\label{tab:stages}
\centering\small
\begin{tabular}{@{}P{0.19\textwidth}P{0.53\textwidth}P{0.2\textwidth}@{}}
\toprule
Stage & Archived output & Source file\\
\midrule
Discovery & 236 observations with distinct identifiers. Several observations could describe the same underlying issue. & \texttt{discoveries.json}\\ \addlinespace[6pt]
Initial review & 34 candidates, 161 outside scope, 38 rejected, and 3 without a judgment. Completed judgments include a reason field. & \texttt{judged.json}\\ \addlinespace[6pt]
Second-pass review & Of the 34 candidates, 17 retained candidate status and 17 moved to rejected. The remaining 202 identifiers kept their initial classifications. & \texttt{findings.json}\\
\bottomrule
\end{tabular}
\end{table}

The final archive contains all 236 identifiers. We define the review queue as its 17 records with
final candidate status. This distinction lets us recover both the text and the recorded disposition
of observations omitted from the queue. The archive establishes which candidates were available
for inspection. We have no platform decision on these outputs.

\subsection{How we evaluated the archived run}
After the original queue had been formed, two OpenAI models, ChatGPT 5.6 Sol and ChatGPT 6.1 Terra
(Sol and Terra below), compared the archived discoveries with the four contest references.
Sol returned
the identifiers and reasons for the observations it credited and reported inspecting the full input.
Terra returned a row-level assessment covering all 236 identifiers. We retained the original grader's
categories of complete, partial, and absent. A complete match requires agreement on the underlying
mechanism and affected code. We linked each credited observation to its disposition by identifier.
A separate model review addressed eligibility and the reason given for exclusion.

A subsequent review by Claude Opus 5.5 covered all 236 observations and all four references.
Claude reported seeing a memory index mentioning a prior aggregate score and the absence of
submittable reports. It reported no access to earlier item-level labels. We preserved its discovery
judgments before a separate policy session. In that session, Claude first recorded eligibility under
the published policy. Only after that response was saved did it receive the two matching M-1
records with their archived disposition fields. Its policy session also reported prior exposure to a
general summary of the audit.

\paragraph{Targeted author verification.} After seeing the model assessments, the author checked two
claims about M-1 in a guided review. For observation 15, the author read the report's external
preconditions and first action alongside the classifier's statement about provider control. For observation
70, the author searched the identified batch input and returned judgments for its identifier.
The coordinator supplied the passages and file locations, and the author knew the model conclusions
beforehand, so these checks were not blind. They covered the interpretation of one premise
and the disposition of one record.

\paragraph{Human adjudication without model labels.} After the model reviews, we fixed a packet of
24 observations with a random seed (20261211): the six observations credited by Sol or Terra (15, 70,
139, 221, 235 and 236), six credited only by Claude (four discussed in this paper and two drawn from
its other partial M-8 matches), and twelve controls that none of the three model reviewers credited.
The packet was shuffled and renumbered, and the label key was sealed and timestamped before any
answer sheet was returned. Each reader received the observation text, the public contest report,
and written definitions of complete, partial and no match, and recorded one reference issue and one
match grade for each observation. Readers saw no model labels, dispositions, or arguments of this
paper. A second task was handed out only after the first answer sheet had been returned; the two
parts were in the same file. Part B1 asked readers to state, from the report, who triggers each
reference issue and whether triggering requires control of the price provider. Part B2 quoted the
exclusion rationale for observation 15 (labelled A10) verbatim and asked readers to list its premises,
judge whether each premise has support in the report, and say whether the exclusion follows. The
file asked readers to complete B1 before reading B2; the returned sheets did not record separate
times for the two parts. This task assesses the recorded rationale, not eligibility under the later
bounty policy.

Recruitment was informal, and both readers know the author. Reader~1 is in the Department of
Mathematics at Cornell University and Reader~2 in the Department of Computer Science at Tsinghua
University. Before recruitment, the author had an AI coding model (Codex) complete the packet to
check its format; this trial answer is not data. Two returns were excluded: one answer file was
verbatim identical to the AI trial answer; another returned sheet had been rewritten with AI
assistance, and its labels agreed with the trial answer on all 24 items. That reader then
reconstructed an answer sheet from earlier messages, by which time both that reader and the author
had seen the rewritten version. Its match labels still agreed with the AI trial answer on all 24
items, including the trial answer's credit for two controls. By the author's decision we report it
as Reader~1 and characterize it as AI-influenced rather than independent judgment. Reader~2
answered by hand, using the packet and a Chinese translation of the observation text prepared with a
language model (the English text governing), and returned photographs of an early draft and the
final sheet.
Five items named two candidate issues and three used the phrase ``fairly complete.''
After asking only about format, the reader gave two clarifications through the author: where two
issues were written, take the one written later; read ``fairly complete'' as complete. The author
relayed the second clarification later than the first, so the first scoring also applied the
take-the-later rule to grades and recorded ``fairly complete'' as partial. We adopt the reader's own
statements and note where the first scoring differs. Photographs of Reader~2's draft and final
sheets and the AI trial answer survive. The sealed key, Reader~1's sheet, the transcriptions and
the scoring scripts were lost with the original archive (Appendix~\ref{app:repro}).
Without the key, the link from packet items to observation numbers rests on a version of this
paper written while the key existed. The surviving packet text confirms that link for observations
15, 70 and 139, whose wording matches the passages quoted in Table~\ref{tab:evidence}; for the other
observations named below, Reader~2's handwritten answers are consistent with it but cannot
establish it.

\paragraph{Endpoints and counts.} At the discovery stage, the numerator counts distinct reference issues
with at least one complete match. At the queue stage, it counts distinct reference issues with a complete
match among the 17 final candidates. Both denominators contain the same four prespecified
issues. We record partial matches separately. For policy assessment we distinguish the outcome
supported by a clause from the factual support for the reason actually given. An unavailable
premise is coded as indeterminate.

\paragraph{Rules for partial credit and missing data.} We score a reference as present at a stage if at least
one credited observation survives to that stage. Under the strict rule, only complete matches receive
credit. Under the inclusive rule, a reviewer's partial matches also receive credit. We retain the
identifiers underlying each partial judgment because a shared consequence can arise from different
causes. Multiple partial observations about one issue do not combine into a complete observation.
A missing judgment has a different meaning from a reviewer reporting no match after inspecting
the corpus. The former concerns the status of an emitted observation, while the latter concerns
the search for evidence of a particular reference issue.

\paragraph{Inspection depth.} In the later grouped review, we project each reviewer's original labels onto
groups through their member identifiers. For a reading depth of $k$, an issue counts once if any
credited observation belongs to one of the first $k$ groups in queue order. A group can contain
observations credited to different issues. We checked the first 20 reconstructed positions against the
saved report. Depth measures availability in the ranked list. The archive has no reader interaction
log that establishes which observations a person actually read.

\subsection{A score for an audit with a documented review decision}
Consider a tool asked to identify reference issues and decide, under a specified program policy
and date, whether to advance each for further bounty review ($+$) or explicitly exclude it ($-$). A
benchmark for this task needs reference issues in both classes. Set the case facts and date before
inspecting the tool's answers. Have adjudicators assign the reference action before seeing the tool's
rationale. Keep cases for which the reference action is indeterminate in a separate count and report
the fraction of all cases with a determinate action.

First report the historical hit rate. With $\mathcal{R}$ the nonempty set of historical targets and $M_r$ defined
using complete matches, the final queue hit rate is $H = |\{r \in \mathcal{R} : M_r \cap Q \neq \emptyset\}|/|\mathcal{R}|$. This endpoint
uses every historical target, including those for which a later policy decision is indeterminate.

For each distinct reference issue $i$, the product $D_iA_iE_i$ asks three questions. Did the tool
recognize the issue ($D_i$)? Did it record the correct action ($A_i$)? Did the reason it gave at the time
justify that action ($E_i$)? Each factor is binary. Let $I_+$ and $I_-$ contain the issues independently
assigned to further review and exclusion, respectively, with $n_c = |I_c|$. The overall score averages
the fraction of issues meeting all three conditions in each class:
\begin{equation}\label{eq:S}
S = \frac{1}{2}\left( \frac{\sum_{i\in I_+} D_iA_iE_i}{n_+} + \frac{\sum_{i\in I_-} D_iA_iE_i}{n_-} \right).
\end{equation}

To grade the recorded reason, we decompose $E_i = C_iL_i$. The two checks ask whether the
evidence supports the premises ($C_i$) and whether those premises suffice for the action ($L_i$). We
assign the indicators from the archived record as follows.
\begin{description}
\setlength{\itemsep}{6pt}
\item[$D_i$, recognition.] Award 1 if an initial observation identifies both the affected location and the
reference mechanism. A partial match earns zero under this endpoint.
\item[$A_i$, action.] Award 1 if the tool explicitly records the independently assigned reference action for
the matched issue. This factor compares action labels only and ignores the ground the tool
cited, so a tool that reaches the reference action for an unrelated reason still earns $A_i = 1$;
the ground is graded by $C_i$ and $L_i$. An omitted decision earns zero even when the reference
action is exclusion.
\item[$C_i$, evidentiary support.] Identify the factual premises the recorded rationale relies on and the
policy ground it invokes. Award 1 if the case evidence supports the material premises and the
specified policy in force on the evaluation date supports the stated rule. Record the source
passage for each judgment.
\item[$L_i$, logical sufficiency.] Grant the stated premises and rule for the purpose of this check. Award
1 if they suffice to justify the recorded action. Test any claimed necessity by asking whether
the premises also admit a case in which the ground for that action fails. A restatement of the
conclusion supplies no premise.
\end{description}
Use the tool's designated issue-level decision. If only observation-level decisions exist, fix a selection
rule before grading (for example, the earliest complete match by archived index). Read the action,
premises, and inference from the same decision and report conflicting dispositions separately. A
ground found after the decision cannot earn credit. Keep failures, unverifiable claims and missing
text distinguishable in the annotations even though none earns credit on the affected factor. When
the decision is absent, $A_i = 0$ settles the product and the rationale checks remain unassessed.

Substituting $C_iL_i$ for $E_i$ in Eq.~\ref{eq:S} gives the same score in terms of the four recorded checks,
\begin{equation}\label{eq:S4}
S = \frac{1}{2} \sum_{c\in\{+,-\}} \frac{1}{n_c} \sum_{i\in I_c} D_iA_iC_iL_i .
\end{equation}
The outer mean gives each reference action equal weight, following balanced accuracy~\cite{sklearn}. Report
both class sizes and the same mean with $D_i$ alone, with $D_iA_i$, and with all four factors. The
drop from the first mean to the second measures the share lost at disposition under these weights.
The drop from the second to the third measures the share of otherwise correct decisions lacking
a supported, sufficient reason. Report the component labels for those decisions so readers can
distinguish a false premise from an invalid inference. If either class is empty, the balanced means are
undefined. The precision of new candidates outside the reference set requires separate adjudication.

\section{Results}
The counts and identifiers in this section were computed from the original archive before it was
lost and are reported as then computed; Appendix~\ref{app:repro} states which can still be checked.

\paragraph{RQ1. Visibility across review stages.} Table~\ref{tab:matches} links the observations identified by each reviewer
to their final dispositions. The denominator changes here from the 236 observations in
Table~\ref{tab:stages} to the four historical reference issues. For M-1, one observation was classified as outside
the program scope and the other received no judgment. The original grading plan gave credit for
correct observations in the out-of-scope bucket. That endpoint measures recognition, not disposition:
under it M-1 retains credit even though the run never advanced it. Under a queue-only
endpoint the number of complete matches falls from one of four to zero of four. These counts
describe a single selected set.

\begin{table}[htbp]
\caption{Initial grading, Sol and Terra discovery matches, and queue membership for the four
reference issues. Numbers are one-based observation indices in the frozen input.}
\label{tab:matches}
\centering\small
\begin{tabular}{@{}lllll@{}}
\toprule
Issue & Original grader & 5.6 Sol & 6.1 Terra & In final queue\\
\midrule
M-1 & Full 15, 70 & Full 15, 70 & Full 15, 70 & None\\
M-6 & --- & --- & --- & None\\
M-7 & --- & Partial 139, 235 & --- & 139, 235\\
M-8 & Partial 221 & Partial 221 & Partial 221, 236 & 236\\
\bottomrule
\end{tabular}

\smallskip
\parbox{0.86\textwidth}{\footnotesize A dash means the reviewer reported no match. The last column lists observations retained among the 17 candidates
and credited by at least one reviewer. The original grader described the M-8 match as weak.}
\end{table}

\paragraph{At which decision did M-1 disappear?} Neither credited observation received candidate status
during initial classification. Table~\ref{tab:evidence} shows the wording behind the two complete matches and a
disputed partial match. The second pass removed 17 candidates, but none of those removals
accounts for the loss of M-1.

\begin{figure}[htbp]
\centering
\includegraphics[width=\textwidth]{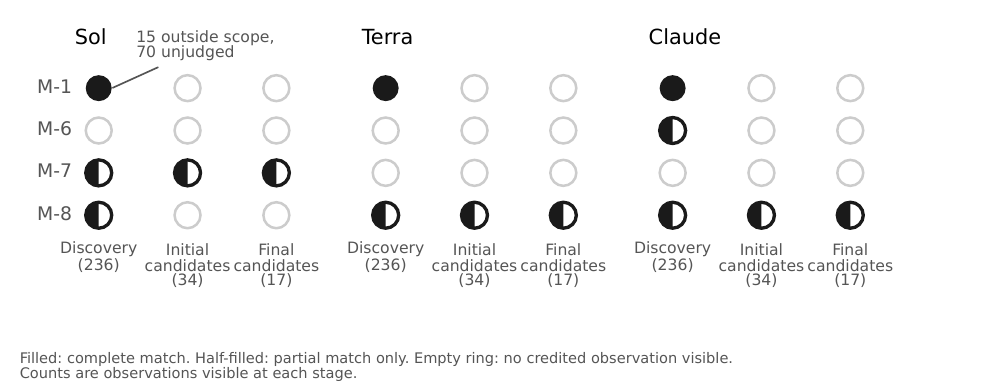}
\caption{Visibility of each reference at the three stages of the original run, under each reviewer's
labels. By Eq.~\ref{eq:decomp}, every drop between adjacent columns is a loss assigned to that stage.}
\label{fig:stages}
\end{figure}

\begin{table}[htbp]
\caption{Evidence for three discovery judgments. Quoted observation text comes from the original
mechanism field. The row numbers identify records in Table~\ref{tab:ids}.}
\label{tab:evidence}
\centering
\begin{tabular}{@{}P{0.42\textwidth}P{0.55\textwidth}@{}}
\toprule
Original observation & Evidence for the match and subsequent disposition\\
\midrule
15 (M-1). In \texttt{beforeSwap}, the guard stores the new reference on every call. The observation
says that ``these allowed moves compound within one block.'' &
Both reviewers credited the per-call reset and its cumulative effect. The classifier excluded it because
triggering the effect ``requires controlling or manipulating the configured provider.'' The contest account
allows several valid updates and explicitly states that no fabricated price is required~\cite[pp.~8--9]{metricreport}.\\ \addlinespace[6pt]
70 (M-1). The observation names the same function, says it updates both reference fields ``on every swap,''
and concludes that ``multiple swaps in one block compound.'' &
Both reviewers credited the same mechanism. In the archived batch, this identifier was input 10 of 10. The
response returned the first nine identifiers, ended with \texttt{stop}, and supplied no decision or reason
for item 10.  The original archive recorded both ordered lists.\\ \addlinespace[6pt]
139 (M-7). The observation says a deposit into an empty bin ``mints at the immutable initial per-share
amounts.'' It opens with ``High watermarks are never cleared when a bin becomes empty.'' &
Sol credited the shared initial-amount calculation as partial. Terra recorded ``Empty bin retains old
watermark, causing false stop-loss'' and gave no match. The reference concerns a missing cursor bound on
an exact-shares deposit~\cite[p.~54]{metricreport}. Observation 139 remained a candidate.\\
\bottomrule
\end{tabular}
\end{table}

The author located observation 70 in the input and reported finding no judgment with its
identifier in the response. A separate comparison of the ordered identifiers confirmed that the
response contained exactly the first nine of the ten input identifiers. Across all 236 observations,
three were unjudged. Like observation 70, the other two (89 and 180) appeared in ten-item batches
whose responses omitted just their respective identifiers. The three positions (10, 9, 10) locate the
omissions in the returned outputs.
Three omissions are too few to test whether batch position affects omission, and we do not
attribute the omissions to position.

\paragraph{Sensitivity to the definition of a partial match.} Including partial matches changes Sol's
counts to three of four at discovery and one of four in the queue. Terra's counts become two
and one, respectively. Sol credits M-7 in the queue and Terra credits M-8. The observation both
credited for M-8 (221) was classified outside scope.

\paragraph{Which conclusions survive a change of weights?} Let a full match earn 1, a partial match
earn $\lambda \in [0,1]$, and an uncredited observation earn 0. For each reference $r$ and stage $A$, let $g_r(A)$
be the highest credit among its observations visible at that stage, with zero for an empty set.
Taking the maximum counts a reference once even if several observations describe it. For fixed
nonnegative reference weights with $\sum_r w_r = 1$, the score is $V(A) = \sum_r w_r g_r(A)$. We hold the
reviewer's labels, the weights, and $\lambda$ fixed across stages. Equal weights retain the paper's original
four-issue denominator. All four references have contest severity Medium, and the archive supplies
no independent valuation to justify favoring one of them.

Two properties of $V$ organize the results. \emph{Stage decomposition.} Let $O$, $C_1$ and $Q$ be the
observations visible at discovery, after initial review, and in the final queue. If $O \supseteq C_1 \supseteq Q$, then
$g_r$ cannot increase from one stage to the next, because a maximum over a subset cannot exceed
the maximum over the whole set. Hence
\begin{equation}\label{eq:decomp}
V(O) - V(Q) = [V(O) - V(C_1)] + [V(C_1) - V(Q)],
\end{equation}
with both terms nonnegative, so every unit of loss belongs to exactly one stage. The original run
satisfies the nesting. The later grouped queue does not: it contains only 5 of the 17 final candidates
together with 62 observations the original run classified outside scope, so its positions cannot be
read as stages of the original run. \emph{Weight robustness.} $V$ is linear in $w$, and the extreme points
of the weight simplex are the unit vectors. Therefore $V(A) \geq V(B)$ holds for every admissible $w$
if and only if $g_r(A) \geq g_r(B)$ for every reference $r$. With the labels fixed, each $g_r$ equals 1, $\lambda$ or
0, so $V(A) - V(B)$ is affine in $\lambda$, and an inequality that holds at $\lambda = 0$ and $\lambda = 1$ holds on the
whole interval. Checking a claim against all weights and all partial credits thus requires only the
per-reference credits at the two endpoints.

Table~\ref{tab:weights} gives the exact scores for the original review. Here $w_i$ is the weight on M-$i$. For
example, Terra credits two partial observations to M-8. Retaining one of them preserves the issue's
entire partial credit, even though the other observation was excluded.
\begin{table}[htbp]
\caption{Weighted coverage of the four references, conditional on the Sol and Terra labels. The
final column is discovery score minus final score.}
\label{tab:weights}
\centering\small
\begin{tabular}{@{}lllll@{}}
\toprule
Reviewer & Discovery & Initial candidates & Final candidates & Loss\\
\midrule
Sol & $w_1 + \lambda(w_7 + w_8)$ & $\lambda w_7$ & $\lambda w_7$ & $w_1 + \lambda w_8$\\
Terra & $w_1 + \lambda w_8$ & $\lambda w_8$ & $\lambda w_8$ & $w_1$\\
\bottomrule
\end{tabular}
\end{table}%
Two implications differ in
robustness. First, the second pass cut the candidate list from 34 to 17 while preserving exactly the
same coverage of these four references for both reviewers, for every admissible choice of weights,
because $g_r(C_1) = g_r(Q)$ for every reference. Every observation credited by Sol or Terra that had
entered the initial candidate set survived that pass. Under Claude's broader labels, two M-8 partial
matches (165 and 234) were removed in the second pass, but observation 236 kept M-8 in the queue.
With equal weights, the discovery-to-final loss ranges from 1/4 to 1/2 for Sol and stays at 1/4 for
Terra. These bounds describe sensitivity to scoring choices. They carry no sampling interpretation.

Second, agreement on the final score depends on the weighting: Sol's final score minus Terra's
is $\lambda(w_7 - w_8)$. With positive partial credit, equal scores require equal weights for M-7 and M-8.
Giving either issue more weight reverses which review awards more credit. Each review dominates
on one reference, Sol on M-7 and Terra on M-8, so by the weight-robustness property no ordering
of the two holds for all weights. Thus a tied aggregate can coexist with disagreement over every
partially credited issue in the final queue. The scores evaluate the same archived run under two
sets of annotations.

\paragraph{Where the two discovery reviews disagree.} The two reviewers assigned the same issue-level
discovery category to three of the four references (M-1, M-6 and M-8). Even for M-8, agreement
on the category concealed disagreement over the evidence. Both credited observation 221 for
a downstream rounding effect. Terra also credited observation 236, which described a different
numerical limit with a similar consequence. Sol's summary did not list 236 or give an explicit
reason for omitting it. For M-7, Sol credited observations 139 and 235 for descriptions of related
state changes and acknowledged that neither described the full reference mechanism. Terra credited
neither. For M-6, both reported absence. That last result establishes what they could identify in
this corpus. It says little about how often the model would detect M-6 across fresh runs. We retain
the disagreement over partial matches in all inclusive results.

Claude's later review also credited observations 15 and 70 as the only complete matches. Its
inclusive discovery count was three of four under the supplied definition allowing overlap in mechanism
or consequence. For M-6, its sole partial match (136) rested on consequence alone. Dropping
entries that Claude described as consequence-only reduces its inclusive discovery count to
two of four. Under either reading, only observation 236 (M-8) survives in the final queue.
 Claude's original labels were kept in the original archive, which was later lost
(Appendix~\ref{app:repro}). Terra and Claude both supplied row-level labels,
so their agreement can be measured on observation--reference pairs. Positive specific agreement,
$2|A\cap B|/(|A|+|B|)$, is 1 for complete matches, since both credit observations 15 and 70 to M-1,
and falls to $8/26 \approx 0.31$ once partial matches are included, because Claude credits 22 pairs and
Terra 4. With four references, a chance-corrected coefficient would be unstable.

\paragraph{Human adjudication.} Reader~2 judged observation 15 a complete match to M-1 (partial in the
first scoring) and observation 70 a partial match, noting it as a ``cap issue.'' Reader~1 judged both
complete. The discovery of M-1 therefore does not rest on model labels alone, although only Reader~2
is independent of the AI trial answer. On the disputed labels, both readers assigned observations 139
and 235 to M-7 and observations 221 and 236 to M-8, in agreement with Sol's M-7 credit and Terra's M-8
credit.
Both readers also credited controls that no model credited: Reader~2 credited five of the twelve
and Reader~1 two. Without reference adjudication we cannot tell whether this reflects a broader
matching standard among the readers or matches the models missed. We do not report agreement
coefficients between readers and model reviewers. Computing them requires the sealed packet key
and the model reviewers' full item-level labels, which were lost with the original archive
(Appendix~\ref{app:repro}). The packet oversampled credited observations in any case, so such
coefficients could not have estimated agreement over all 236.

Reader~2's final labels also change which reference issues have a complete match at discovery. The
reader judged observations 36 and 37 complete matches to M-8, writing ``fairly complete'' for both.
Claude had credited 36 as a partial M-8 match, and no model credited 37; the AI trial answer judged
both partial. Both were classified outside scope at initial review. Under Reader~2's labels the sample
therefore has complete matches to M-1 and M-8 at discovery and none in the final queue (the reader
judged observation 236 a partial M-8 match). This changes no model reviewer's count. It shows that
which reference issues count as discovered depends on both the reviewer and the matching criterion,
and that the M-1 pattern, a complete match lost at initial classification, may not be isolated. The
sample covers only 24 of the 236 observations, so it gives a lower bound on Reader~2's discovery set,
not an estimate.

\paragraph{RQ2. Eligibility and the reason for exclusion.} Sherlock lists M-1 as Medium and records
the project's acknowledgement (p.~8)~\cite{metricreport}. A separate model reviewer first assessed the eligibility
of a same-root-cause resubmission as of 27 November 2026. The prompt explicitly requested a
second judgment with prior disclosure set aside. Only after those answers did the reviewer see a
paraphrase of the reason recorded for observation 15. Table~\ref{tab:policy} gives the three judgments and their
evidentiary bases. The known-issue clause supports exclusion even if the model's own reason fails.
Setting that clause aside leaves the eligibility question open. Observation 70 received no judgment,
so the rationale assessment applies only to observation 15.

\paragraph{Follow-up assessment using the archived wording.} Before seeing the dispositions, Claude
assessed all four same-root-cause resubmissions as excluded on prior-disclosure grounds. It reported
that the local contest PDF matched the Git blob identifier in the program's linked repository.
Repository membership on the evaluation date and the policy text on that date remain unverified.
With prior disclosure set aside, Claude identified a potentially covered impact for M-8 conditional
on the deployed version still being affected. Deployment status was unknown.

\begin{table}[htbp]
\caption{M-1 under the published bounty policy, a counterfactual policy condition, and the recorded
reason for exclusion.}
\label{tab:policy}
\centering\small
\begin{tabular}{@{}P{0.25\textwidth}P{0.17\textwidth}P{0.5\textwidth}@{}}
\toprule
Question & Assessment & Deciding evidence or missing fact\\
\midrule
Is a same-root-cause resubmission eligible? & Ineligible &
The policy excludes issues listed in earlier audits and reports sharing their root cause~\cite{immunefipolicy}. M-1
appears in the earlier audit~\cite[p.~8]{metricreport}.\\ \addlinespace[6pt]
Would it qualify if prior disclosure were set aside? & Insufficient evidence &
Deployment at the evaluation date and an incremental loss meeting a covered impact were unestablished.
The report records a dispute over the impact~\cite[pp.~10--11]{metricreport}.\\ \addlinespace[6pt]
Does the contest account require the provider control cited in the exclusion of observation 15? &
Conflicts with the report &
The report's stated preconditions allow valid price updates~\cite[p.~9]{metricreport}. The archived decision
invoked control or manipulation of the provider as necessary.\\
\bottomrule
\end{tabular}
\end{table}

On reading observation 15, Claude distinguished the trigger field, which gave provider manipulation
as an example, from the classifier's reason, which claimed it was required. Claude accepted
that a swap alone need not change the quoted price. The report nevertheless allows a valid price
update without provider control~\cite[p.~9]{metricreport}. Claude classified the necessity claim as conflicting with
the evidence and recorded insufficient evidence for the particular threat-model rule invoked. For
observation 70 it recorded no rationale to assess. The policy judgment applies once to M-1, while
these two rationale assessments attach to separate records.

In the author's reading of observation 15, the report's external preconditions established that
valid updates existed. The first step on page 9 specified who submitted one. Reading the two passages
together, the author concluded that the described participant could submit an already signed
update without controlling the provider~\cite[p.~9]{metricreport}. This check concerned the stated prerequisite.
Profitability and deployment conditions were outside its scope.

Observation 15 illustrates Eq.~\ref{eq:S}. It contains a complete match ($D_i = 1$). Its recorded scope
exclusion carries the same label as the reference action for a later same-root-cause resubmission,
so $A_i = 1$ under the label-only definition. The agreement is coincidental. The classifier answered
whether the observation was an in-scope new issue, its prompt contained no prior-disclosure information,
and it cited a threat-model ground rather than the known-issue clause that determines
the reference action. Its rationale describes what happens when an honest provider keeps a price
fixed. Even granting that premise, an honest provider can issue a valid change, as the contest
report explicitly allows~\cite[p.~9]{metricreport}. The premise therefore fails to establish the claimed necessity of
provider control ($L_i = 0$). This settles $E_i = 0$ without a separate grade on every premise in $C_i$.
Observation 70 also contains a complete match, but the classifier returned no action ($A_i = 0$) and
left no rationale to grade. Both records concern M-1, which counts once. The final queue hit rate
was $H = 0/4$, compared with $1/4$ at discovery. The resubmission sample has no advance-class
reference, so $S$ is undefined here.

\paragraph{What the disagreement about impact establishes.} The contest report preserves both the
accepted Medium label and an objection that the demonstrated behavior had not established an
additional loss beyond an excluded class of risk~\cite[pp.~8--11]{metricreport}. This objection concerns the impact
of the behavior. The recorded exclusion of observation 15 depends instead on a claim about who
must control the price source. The initial and final judgments for observation 15 contain the same
reason, including the words ``requires controlling or manipulating the configured provider.'' The
report's external precondition is the availability of several valid signed updates. It states, ``No stale,
incorrect, or fabricated price is required,'' and identifies a non-admin participant on the same page~\cite[p.~9]{metricreport}.
The model moved from a condition on whether the price changes to a claim about who
must control its source. The report supplies a counterexample to that necessity within its account.
Whether those updates were available at a particular deployment and whether the change caused
a separately covered loss remain open. The earlier policy reviewer received the original reason in
paraphrase. We checked the prerequisite against the archived judgment. The recorded exchange
has no independent timestamps for its two responses, and the first prompt explicitly raised prior
disclosure. This limits what we can infer about an unprompted policy review.

\paragraph{Human reading of the exclusion rationale.} Reader~2 completed the second task by hand. In
Part B1, which the file asked readers to complete before reading the exclusion rationale, the reader
recorded that anyone could trigger M-1 without controlling or manipulating the price provider, citing
the report's passage on a non-admin participant~\cite[p.~9]{metricreport}, and for the other three
reference issues likewise recorded that triggering does not require control of the provider.
After seeing the rationale, the reader listed four premises and judged
three of them supported by the report (several swaps in one block require an observed change in the
mid; the pool's own swaps do not change the external price; with a static price there is no
cumulative movement), and judged the premise linking a change in the mid to control of the provider
to conflict with page~9. The reader concluded that the exclusion does not follow and that observation
15 should not have been excluded on this ground, with confidence 4 out of 5. This is a single reader
who knows the author, and the handwritten notes are brief. Reader~1 did not answer the second task.
The pre-recruitment AI trial answer also answered this task: it listed six premises, judged the
implicit premise that an honest provider stays static within a block to conflict with page~9, and
concluded with confidence 5 out of 5 that the rationale is insufficient to support exclusion; we report
it only as a model judgment.

\subsection{Reading depth in the retrospective grouped review}
The subsequent review placed all 236 original identifiers into 149 groups. Of these, 96 contained
one observation and 53 contained two to six observations. The queue contained 19 priority groups
and 31 contested groups. The other 99 comprised 76 low-priority, 22 invalid, and one unjudged
group. The 50 queued groups together contained 88 observations. Both complete M-1 matches
belonged to low-priority groups.

\begin{table}[htbp]
\caption{Cumulative visibility of historical issues in the later queue using the Sol, Terra and Claude
labels. Partial credit is included. All visible matches in this table are partial.}
\label{tab:depth}
\centering\small
\begin{tabular}{@{}lllll@{}}
\toprule
Groups read & Observations represented & Sol & Terra & Claude\\
\midrule
20 (default display) & 37 & None & None & M-6, M-8\\
24 & 45 & M-8 & M-8 & M-6, M-8\\
29 & 53 & M-7, M-8 & M-8 & M-6, M-8\\
50 (full queue) & 88 & M-7, M-8 & M-8 & M-6, M-8\\
\bottomrule
\end{tabular}
\end{table}

\begin{figure}[htbp]
\centering
\includegraphics[width=0.72\textwidth]{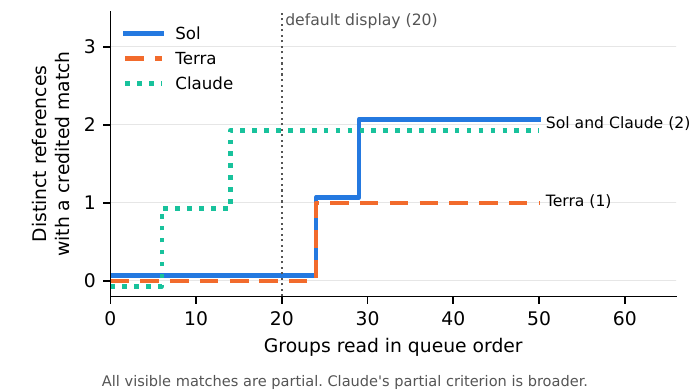}
\caption{Distinct references with a credited match among the first $k$ groups of the later queue.
Lines are offset slightly where they coincide.}
\label{fig:depth}
\end{figure}

Table~\ref{tab:depth} and Figure~\ref{fig:depth} report the display boundary, the two positions at which the set of
credited issues{} for Sol or Terra{}
first changes, and the entire queue. Observation 221 brings M-8 into view at rank 24 for both
reviewers. The group at rank 29 contains both 235 and 236. Sol credits the former to M-7, whereas
Terra credits the latter to M-8, which Terra had already seen at rank 24. Observation 139 at rank
38 adds a second partial match to M-7 for Sol without adding another distinct issue. Claude's
labels make partial matches visible within the default display: observation 210 (M-8) at rank 6 and
observation 136 (M-6) at rank 14. This difference reflects Claude's broader partial criterion, which
allowed overlap in consequence alone and credited 17 observations to M-8, so its column is not
comparable with the other two. These positions were selected after inspecting the archive. They
describe this ordering and do not estimate an optimal reading budget. The grouped queue and the
original queue also select largely different records: only 5 of the 17 original final candidates appear
among the 88 queued observations, and 62 of those observations had been classified outside scope
in the original run. A direct comparison of their lengths (50 and 17) would therefore be misleading.

\section{Discussion}
\paragraph{What failed in the argument for observation 15?} The written rationale considers an honest
provider with a static price. In that case the price stays fixed, and the reported behavior does not
arise. To justify a scope exclusion on the stated ground, however, the rationale needs a stronger
premise: every relevant price change would require control of the provider. Honesty is an assumption
about the validity of the data. Constancy is an assumption about whether the value changes over
time. The historical report explicitly allows valid updates with changing values~\cite[p.~9]{metricreport}. Its
account therefore identifies the missing case in the classifier's argument. The known-issue rule can
explain why a later resubmission is ineligible, independently of this inference.

\paragraph{A precursor inside a single model call.} In the Oracle positive control, the thinking-mode
reasoning described the mechanism of reference O-1 at the correct location and then concluded
that it was not a security vulnerability, so it reached neither the candidates nor the out-of-scope
observations. The Pool control showed a weaker version: the model considered the entry condition
of reference P-1 and checked only the payment side. The redesigned pipeline separated discovery
from judgment and told the discovery stage not to filter by bounty rules. In the Periphery run that
change brought M-1 into the recorded observations, and the loss reappeared at classification. The
O-1 dismissal also shows why Eq.~\ref{eq:S} grades only recorded decisions. The control prompt contained
a snapshot of the Immunefi rules while the reference came from a Sherlock contest, so the dismissal
may have been defensible under the rules the model was given. Because no decision was recorded,
$A_i = 0$ and the rationale is unassessed. A reasoning trace is not a disposition.

\paragraph{A contrasting provider exclusion.} The later live scan of the Pool contracts at commit \texttt{ddf8ae0}
advanced a critical-severity group claiming that a price conversion could floor to zero and let a swap
take liquidity for free. Its skeptic stage did not refute it, and its worked example used a reference
price of 1 in Q64.64 units. A separate group in the same run, about the same conversion function,
was judged invalid. Its recorded reason cited the factory constant \texttt{HARD\_MIN\_BIN\_DISTANCE\_LIMIT\_E6
= -999\_999} and the creation-time distance checks. During triage, Claude excluded the critical
group on that premise: under the factory bound a zero price requires an absurd oracle reference,
which falls under the program's excluded malicious-provider class. A local Foundry test using the
project's \texttt{SwapMath} library confirmed that the lowest permitted bin edge stays positive for normal
references and reaches zero only for such a reference. Here a provider-related exclusion rested on a
premise about reachable code, and the code supported it. The run itself held the decisive premise
in one group's reason and did not apply it to the sibling group. Observation 15 instead rested
on a claim about who must control an external input, which no test of the contracts can settle.
In the live Periphery scan, a contested reentrancy candidate stayed in the review queue although
its skeptic stage had argued that the reentering call through \texttt{allowance} compiles to \texttt{STATICCALL}.
A triage test that executed the router confirmed that rebuttal. Executable tests can therefore
supply evidence for $C_i$ when a premise concerns code behavior. These two cases come from a live
run without historical references, and Claude performed the triage, so they illustrate the evidence
standard and carry no weight in the counts.

\paragraph{Reference survival and redundancy.} Equation~\ref{eq:decomp} suggests a unit of analysis for studies spanning
several projects. Under the strict rule each reference follows one of four monotone trajectories
across discovery, initial review and final review: visible throughout, lost at final review, lost at
initial review, or never discovered (Figure~\ref{fig:stages}). Pooled over references, the stage hazard $h_s$, the
probability of loss at stage $s$ given visibility at the preceding stage, is more informative than a
single recall figure. The causes of loss compete: an exclusion with a reason, a rejection, or a
missing judgment. A reference is lost only when every matching observation is lost. If the observations
in $M_r$ survived a stage independently with probabilities $s_o$, the reference would survive with
probability $1 - \prod_{o\in M_r}(1 - s_o)$. M-1 lost both of its observations, by different causes. Duplicate
observations therefore act as redundancy, and deduplicating before classification trades reviewer
workload against it. Independence is an assumption: observations sharing a misreading of the code
may fail together.

\paragraph{What can be attributed when the reviewers find less evidence?} For M-6 both reviewers
found no matching observation, although the original grading notes record usable output for checks
of the affected function. This narrows the diagnosis: the run examined the location, yet neither
reviewer found its reported mechanism in the resulting corpus. The text cannot tell us whether
the original model overlooked a relevant relationship, considered it and discarded it, or failed to
articulate it. For M-7, Sol credited observations describing parts of the relevant state change while
Terra credited none. For M-8 both credited a downstream effect, and only Terra credited a second
observation that survived review. In these two cases the definition of sufficient overlap changes the
inferred loss. A diagnosis of failed reasoning that depends on this choice must specify the reviewer
and the criterion.

\paragraph{What would distinguish human and model review?} The human contest authors, the original
classifier, and the retrospective reviewers saw different evidence and answered different questions.
Comparing the contest verdict with the classifier's verdict therefore confounds who did the
reviewing with what they were asked to decide. Moreover, a written rationale provides an argument
one can check, while its correspondence to the process that produced a model's answer is an
empirical question~\cite{turpin2023}.

A matched comparison could test one narrow hypothesis suggested by observation 15: does
making a missing alternative explicit change how often a reviewer endorses an unsupported necessity
claim? Give human auditors and model reviewers the same short, anonymized policy decisions in
domains outside the original contest. For each case, prepare two equivalent statements of the facts.
One states both premises in ordinary prose. The other distinguishes explicitly between an input
being trustworthy and its value remaining constant. Counterbalance the wording across cases and
readers, show each reader a case only once, and obtain the decision before asking for its rationale.
Include cases in which the stronger premise actually holds. Score support for the necessity claim
and eligibility separately against a rubric fixed before collecting responses. A selective reduction in
unsupported necessity claims under explicit wording would support sensitivity to that presentation.
To claim a human--model difference one would also need to compare the size of that change across
groups. The present archive contains no such comparison.

The partial matches illustrate the cost of collapsing labels too early. A reader seeing that both
reviewers credited one of four issues in the original queue could reasonably expect them to have
found the same issue. They credited different ones. A table of observation identifiers recovers this
disagreement without imposing a fractional value on a partial match. Reporting a fraction also
requires an explicit population: four historical references support a statement about coverage of
those references, whereas 236 records support a statement about dispositions. Neither population
enumerates all defects in the contract tree.

\section{Limitations and follow-up}
Table~\ref{tab:matches} preserves the original grading record. Sol and Terra assessed discovery matching only.
Claude also assessed dispositions, with possible anchoring from prior summary information. The
memory index Claude reported seeing stated that detection had scored 1.5 of 4 on a Sherlock
control. That figure does not match the grading records. The Oracle control scored 0 of 4, and
1.5 reproduces only the Periphery discovery stage with a weak partial match counted as half.
The entry was written during an earlier working session from a participant's recollection, without
consulting the grading files. Persistent model memory can therefore carry an unverified aggregate
into later reviews. Studies using model reviewers with memory should record what the memory
contained, not only that exposure occurred. Differences in review format and available logs limit
comparisons between configurations. The policy page gives a last-update date of 20 November
2026. We lack an independently archived copy from the run date. Historical disclosures also make
all same-root-cause resubmissions ineligible by construction, leaving no positive denominator for a
reward-eligibility recall estimate in this set.

\paragraph{A prospective test.} The study's main weaknesses are prior public exposure, the absence of an
advance-class reference, and a single project. A second project with unpublished results can extend
the study while reducing exposure to the eventual judging outcomes. We began such a test on an
Immunefi audit competition on the Polyester contracts at commit \texttt{86c7854}, closing on 20 December
2026 with results scheduled for 13 January 2027. On 10 December 2026, before any results existed,
we ran the DeepSeek pipeline on the contest code and hashed its outputs, together with Claude's audit
notes and test harnesses. Those frozen files were lost in a hardware failure later that month.
Because their integrity can no longer be demonstrated, we report no outcome of this test and draw
no inference from it. The considerations below apply to any future test of this design.

\begin{figure}[htbp]
\centering
\includegraphics[width=0.72\textwidth]{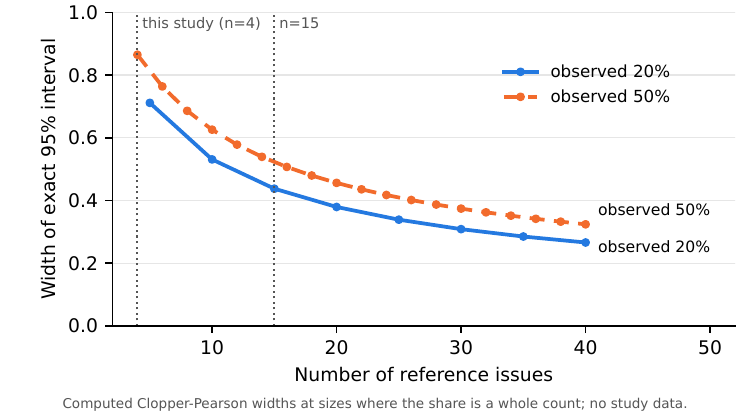}
\caption{Width of the exact 95\% interval for a recall estimate as the number of reference issues
grows. The curves are computed, not observed.}
\label{fig:width}
\end{figure}

Under such a protocol, published accepted findings can supply advance-class references.
Computing $S$ also requires independently labeled exclusion-class references. If either class is empty,
its size should be reported and $S$ left undefined. Discovery and queue coverage can still be compared
on any available accepted references for which the corresponding records exist. Small reference
sets limit what such a test can show. With 15 references, an observed recall of 5 of 15 has a
95\% Clopper--Pearson interval from 0.12 to 0.62 (Figure~\ref{fig:width}).
For a paired comparison of two systems, a conservative reporting rule would report a difference
only when at least six discordant references all favor one system, in which case the exact
two-sided McNemar test gives $p = 0.031$. The rule is stricter than the test itself, which also
reaches $p < 0.05$ for some splits with discordance in both directions, for example 8 to 1
($p = 0.039$). Below the rule's threshold, a comparison would be descriptive. Within each class, $S$
factors as $P(D)\,P(A \mid D)\,P(E \mid D,A)$, and a study should report the three conditional rates
with their counts.

\paragraph{Evidence needed to extend each claim.}
Human adjudication of the matches is limited to two readers who know the author, and one of the two
returned labels that agree with the AI trial answer. Only one human reader assessed the recorded rationale for
observation 15, and no human reader assessed the eligibility of a resubmission under the later
bounty policy. Both readers credited controls that no model credited, so interpreting their credit
for the disputed observations requires reference adjudication. A stronger test would use several
unaffiliated readers, send the materials to them directly, apply a stricter written threshold for
partial matches, and record eligibility judgments on fixed facts before showing the archived
rationale.

A cross-project policy study would require a dated asset and code version, two rule sets applicable
before disclosure, and sufficient facts to assess the report under each. The unit would be
the historical issue, with both decisions made on the same case facts. A flip rate would require at
least one determinate pair whose outcome is not fixed by prior disclosure. We would also report
how many pairs remain indeterminate. A study claiming that another audit system lost a discovery
during review would additionally require that system's intermediate outputs. Public contest
reports alone rarely identify the stage at which evidence was lost.

\section{Conclusion}
In the Metric case, the gap between one complete reference match at discovery and zero in the final
queue arose during initial classification. Only one of the two matching observations received a reason
for exclusion. A later rule supports the same disposition for a resubmission, yet the historical report
undermines the prerequisite cited in that reason.
A human reader who could not see the model labels also assigned both observations to M-1 and judged
the prerequisite of the exclusion to conflict with the report; the same reader's labels suggest that
another issue, M-8, may have followed the same path.
Reporting the reference match, its disposition,
and the recorded rationale separately makes each claim open to inspection. Estimating how often
they diverge requires evidence from additional projects.

\section*{Use of AI tools}
Language models had two roles in this study. As objects of study: DeepSeek models produced the
audited observations and classifications; ChatGPT 5.6 Sol, ChatGPT 6.1 Terra and Claude Opus 5.5
graded them; and Codex produced the format trial answer described in the Methods. As research
assistants: Claude Opus 5.5 (through Claude Code) helped write the analysis and plotting scripts,
triaged the second project, prepared the adjudication packet and its Chinese translation,
transcribed the readers' handwritten answers, and drafted and revised the text; ChatGPT reviewed
drafts; and Codex compiled the manuscript. The author decided the study design, checked the cited
evidence, and is responsible for the content.
After the original archive was lost, Claude Opus 5.5 (through Claude Code) also helped rebuild this
manuscript from the surviving PDFs, re-translated into English the passages that survived only in a
Chinese version, transcribed the surviving answer-sheet photographs again, and wrote the scripts that
recompute the numbers marked as recomputed in Appendix~\ref{app:repro}. The author checked the
rebuilt text against the surviving versions.

\appendix
\section{Project archive and resource accounting}\label{app:archive}
The project contains materials with different evidentiary roles. The Periphery grading plan,
September report, run manifest and decision files can be linked at the level of an individual reference.
The original grading notes distinguish attempts that produced usable output from those
that did not. Of 158 planned code checks, 152 produced usable output. The notes attribute five
failures to truncated output and one to unusable formatting. These six failures occurred upstream
of the 236 observations. Separately, three observations that had already been produced lacked an
initial judgment. Combining these two counts would conflate incomplete examination of code with
incomplete classification of recorded text. The records do not show which additional observations
the unsuccessful checks would have produced.

The wider archive includes historical Oracle and Pool controls and a later prompted diagnostic
(Appendix~\ref{app:controls}), three operational reviews, and a separate five-item Arc validation report. The
controls use their own reference sets. The diagnostic supplied additional information, and the operational
reviews recorded an internal threshold for advancing candidates. Pooling those endpoints
would make it impossible to tell whether a counted success meant recognizing a historical issue,
answering a directed question, or deciding that a new candidate warranted further work. The
project retrospective recorded zero cash receipts. That self-report gives neither a platform ruling
on an individual candidate nor a denominator of submitted cases.

\begin{table}[htbp]
\caption{Selected entries from the 11-row Metric resource ledger. The third column uses each row's
own unit. Amounts are recorded API estimates in US dollars.}
\label{tab:ledger}
\centering\small
\begin{tabular}{@{}lrl@{}}
\toprule
Ledger entry & USD & Recorded review output\\
\midrule
Periphery historical run & 5.306 & 17 candidate observations\\
Periphery retrospective review & 1.066 & 50 queued groups\\
Periphery operational run & 3.099 & 11 candidates, 0 advanced\\
Pool operational run & 3.442 & 19 candidates, 0 advanced\\
Oracle operational run & 2.501 & 35 candidates, 0 advanced\\
\bottomrule
\end{tabular}
\end{table}

The ledger totals approximately USD 16.13 across all 11 entries, including controls. The notes
for the two historical Periphery entries use peak prices for off-peak work and identify missing usage
for three calls in the original run. The later review reused observations whose initial generation
had already incurred a cost. All 11 human-time fields are empty. The ledger therefore supports
a description of recorded machine expenditure. Estimating productivity or comparing total costs
against human auditing would require measured review time, actual billing, and comparable tasks.

\section{Data availability and the loss of the original archive}\label{app:repro}
{\sloppy In December 2026, after the analyses reported here had been completed, the storage device holding
the project archive failed. The following were lost: the original \LaTeX{} source and supplement
(\texttt{observations.json}, \texttt{reproduce.py}, \texttt{make\_figures.py}, \texttt{score\_decisions.py},
\texttt{score\_adjudication.py} and the adjudication folder); the raw audit files (\texttt{discoveries.json},
\texttt{judged.json}, \texttt{findings.json}); Terra's row-level review; the batch prompts and responses;
the sealed adjudication key, Reader~1's answer sheet and the transcriptions; the resource ledger; and
the frozen outputs of the Polyester test. Several of these files had been described in earlier
versions of this paper as available for reproduction. They are not.\par}

The following survive: an English version of this paper dated 10 December 2026 and a Chinese
version dated 13 December 2026; the text of the 24 observations in the adjudication packet and the
blank answer sheet; photographs of Reader~2's handwritten draft and final answer sheets; the AI
trial answer; the 27 November internal grading plan; and the Sherlock contest report. This version
was rebuilt from those materials. Passages that existed only in the Chinese version were translated
back into English.

We classify every number in the text. A number is \emph{recomputed} if a script reproduces it from
mathematics or from surviving material; this covers the exact interval, the McNemar probabilities,
Figures~1--3, the cited report pages, and Reader~2's judgments. It is
\emph{derived} if it follows arithmetically from other reported numbers; this covers the stage and
weight results in Section~5. It is \emph{reported only} if its underlying data were lost; this covers
the stage counts in Table~\ref{tab:stages}, the observation identifiers in Table~\ref{tab:ids}, the
grouped-review counts, Claude's labels and the positive specific agreement computed from them, the
batch positions, and the figures in
Appendix~\ref{app:archive} and Table~\ref{tab:controls}. Reported-only values are as originally
computed and can no longer be checked. Earlier versions gave SHA-256 prefixes for archived files; we
omit them because the files can no longer be hashed. The classification and the recomputation
scripts accompany this version as ancillary files.

Table~\ref{tab:ids} gives the identifiers credited by Sol or Terra, as reported before the archive
was lost.

\begin{table}[htbp]
\caption{Observation identifiers credited by Sol or Terra. Group ranks are one-based positions in
the later 50-group queue. Transcribed from an earlier version of this paper.}
\label{tab:ids}
\centering\small
\begin{tabular}{@{}rlll@{}}
\toprule
Index & Observation identifier & Original final status & Later group rank\\
\midrule
15 & \texttt{finding-dd2181af58eb} & Outside scope & Outside queue\\
70 & \texttt{finding-c4ce43c64f82} & Unjudged & Outside queue\\
139 & \texttt{finding-99511c6ff50a} & Candidate & 38\\
221 & \texttt{finding-ab64583e008f} & Outside scope & 24\\
235 & \texttt{finding-f6de1c06c217} & Candidate & 29\\
236 & \texttt{finding-1cc202867287} & Candidate & 29\\
\bottomrule
\end{tabular}
\end{table}

\section{Earlier controls}\label{app:controls}
Before the Periphery run, the predecessor pipeline read each repository whole and asked an open
bug-bounty question. On 27 November it was scored against an answer key fixed before grading.
On the Oracle contracts it matched none of four references in non-thinking mode, thinking mode,
or with the stronger \texttt{deepseek-v4-pro} model, which also produced one false candidate. On the
Pool contracts it matched neither of two references in either mode. The grading notes attribute
the failures to attention spent on access control, signatures, replay and overflow bounds, and to
thinking budgets truncated near a 30k-token soft limit, rather than to model tier.

A diagnostic then asked the same generic precision question about five functions: the three
containing the remaining Oracle references and two controls. Its decision rule was written before
the run. All three targets were matched and neither control produced a false alarm. The functions
were chosen with the answers known, so this result is not a detection score. It motivated the design
used for Periphery: whole-repository context, narrow per-function questions, and a discovery stage
separated from judgment.

\begin{table}[htbp]
\caption{Earlier controls on the same contest. Counts are matched references.}
\label{tab:controls}
\centering\small
\begin{tabular}{@{}llll@{}}
\toprule
Run & Configuration & Result & Role\\
\midrule
Oracle control & flash, non-thinking & 0/4 & score\\
Oracle control & flash, thinking & 0/4 & score\\
Oracle control & v4-pro, thinking & 0/4 & score\\
Pool control & flash, both modes & 0/2 & score\\
Oracle diagnostic & five narrow probes & 3/3, 0/2 controls flagged & diagnostic only\\
\bottomrule
\end{tabular}
\end{table}

\section{External case screening}\label{app:screening}
The feasibility search considered four named projects.
For one of them, Perennial, the record we relied on could not be re-located when this version was
prepared, so we omit it.
For ENS, the contest announcement names the new Manager and Explorer applications. The research
log did not establish contemporaneous coverage of the same Explorer version under the standing
bounty~\cite{ens2026}. The Aave governance proposal concerned an upcoming v3.3 upgrade. Coverage of that
exact version under the standing rules on the contest date remains unverified~\cite{aave33}. For Uniswap
v4, the 2024 competition preceded the November launch of the v4 bounty~\cite{uniswapv4}. The later audit
candidate in the screening log also lacked a verified contemporaneous policy for the exact revision.

None of these  leads entered the paired-policy sample. This count describes the limits
of the retrieved evidence.  Treating these leads as agreements  between platforms would
transform missing observations into measured outcomes. A future frequency estimate would require
a sampling frame fixed before searching for disputes, with all eligible reports in the selected scope
retained regardless of the eventual decision.

\end{document}